\pdfoutput=1
\documentclass[lettersize,journal]{IEEEtran}

\usepackage{amsmath,amsfonts,amssymb,bm}
\usepackage{algorithmic}
\usepackage[ruled,vlined]{algorithm2e}
\usepackage{array}
\usepackage[caption=false,font=footnotesize,labelfont=rm,textfont=rm]{subfig}
\usepackage{textcomp}
\usepackage{stfloats}
\usepackage{url}
\usepackage{verbatim}
\usepackage{graphicx}
\usepackage{float}
\usepackage{xcolor}
\usepackage{multirow}
\usepackage{makecell}
\usepackage{pifont}
\usepackage{booktabs}
\usepackage{bigstrut}
\usepackage{microtype}
\usepackage{tikz}
\renewcommand{\baselinestretch}{0.92}
\usetikzlibrary{arrows.meta,positioning,calc,backgrounds}
\usepackage[hidelinks]{hyperref}

\graphicspath{{./}}
\def\BibTeX{{\rm B\kern-.05em{\sc i\kern-.025em b}\kern-.08em
    T\kern-.1667em\lower.7ex\hbox{E}\kern-.125emX}}
\usepackage{balance}



\renewcommand{\figurename}{Fig.}

\RestyleAlgo{ruled}

\begin{document}
\bstctlcite{IEEEexample:BSTcontrol}

\title{Beyond One-Size-Fits-All: Dynamic Modeling Paradigm Switching \\ for Power System Operations Under Uncertainty}

\author{Zhenghao Yang, Chao Shen,~\IEEEmembership{Student Member,~IEEE},
        and Mingyang Sun,~\IEEEmembership{Senior Member,~IEEE}
}

\maketitle

\begin{abstract}
Power system operations under high renewable penetration contend with growing uncertainty, compounded by pronounced temporal heterogeneity in net-load volatility, tail risk, and binding physical constraints across diurnal and seasonal regimes. Conventional short-term scheduling, however, applies a single static uncertainty formulation across all operating hours, although no individual paradigm, whether deterministic, stochastic, risk-averse, or robust, uniformly dominates across regimes. Moving beyond static modeling, this paper proposes a dynamic paradigm switching framework that formulates sequential paradigm selection within rolling-horizon unit commitment as a state-coupled closed-loop control problem. Coupling heterogeneous lookahead formulations through a unified real-time economic dispatch and state-inheritance mechanism preserves intertemporal constraint consistency across paradigm transitions. An ex-post counterfactual replay benchmark is established to isolate the attainable value of paradigm switching from that of perfect foresight. To capture this value online using strictly ex-ante information, three switching policies are developed: an optimization-based selector, a counterfactual-supervised machine learning model, and a knowledge-guided agentic large language model capable of dynamic formulation adaptation. Multi-season closed-loop simulations on a three-area, 73-bus test system demonstrate substantial cost and supply-adequacy improvements over static-paradigm baselines, revealing an optimal intermediate switching interval. Moreover, the proposed online policies effectively recover this value with high computational efficiency, decision auditability, and extreme-event adaptability.
\end{abstract}


\section{Introduction}

\begin{figure*}[!t]
\centering
\includegraphics[width=0.95\textwidth]{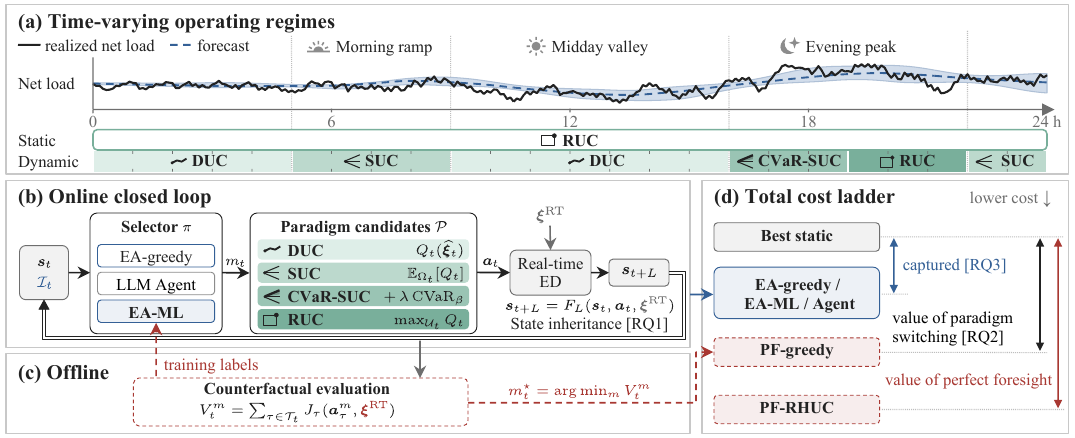}
\vspace{-0.3cm}
\caption{Overview of the dynamic paradigm switching framework. (a) Operating regimes on a representative day; the shaded band is the ex-ante forecast interval of net load, and the paradigm sequence is illustrative. (b) Online selection loop with state inheritance. (c) Offline counterfactual supervision. (d) Total cost ladder of the evaluated policies. Blue and red denote ex-ante and ex-post information, respectively.}
\label{fig:framework}
\vspace{-0.45cm}
\end{figure*}

\IEEEPARstart{T}{he} increasing penetration of variable renewable energy (VRE) introduces significant uncertainty and variability into power system operations \cite{Zheng2015Review, Shen2025PFNN}. Moreover, this uncertainty is inherently non-stationary: net-load volatility, forecast-error tail risk, and binding system constraints vary substantially across diurnal and seasonal timescales \cite{Barrows2020RTSGMLC}, confronting operators with an evolving sequence of distinct operating regimes. Such regime shifts pose a fundamental challenge to short-term operational optimization, where intertemporally coupled decisions must be fixed before the uncertainty is realized.

To address this uncertainty, power system literature has established distinct modeling paradigms differing in how uncertainty is represented and hedged against. Deterministic scheduling relies on nominal point forecasts and exogenous operating reserve rules, leveraging tight mixed-integer formulations for fast computation and lean schedules in calm hours \cite{Carrion2006MILP, MoralesEspana2013Tight}. However, fixed reserve rules overlook spatiotemporal error correlations and reserve deliverability, exposing real-time operations to load shedding under steep ramps and persistent forecast bias. In contrast, two-stage stochastic programming minimizes first-stage commitment and expected second-stage dispatch costs over discrete scenarios \cite{Takriti1996Stochastic, Papavasiliou2013MultiArea}. Although well-calibrated scenarios lower expected costs, computational tractability limits the number of rolling scenarios and may omit rare extremes, while risk-neutral expectations underprotect against tail shortfalls and degrade under distributional shifts.

To overcome the tail insensitivity of standard stochastic scheduling, risk-aware paradigms explicitly limit upper-tail losses or violation probabilities within a probabilistic framework. Risk-averse formulations incorporate conditional value-at-risk (CVaR) to bound or penalize the expected severity of extreme recourse shortfalls \cite{Rockafellar2000CVaR, Huang2014CVaRUC}, while risk-aware forecasting biases forecasts to account for asymmetric operational cost impacts \cite{Zhang2024RAOBF}. Complementarily, chance-constrained optimization caps constraint-violation probabilities below prescribed risk tolerances via analytical or scenario approximations \cite{Wang2012CCUC}. Although these approaches enhance adequacy during volatile periods, their offline-calibrated risk weights, bias parameters, and confidence levels remain fixed across horizons. Consequently, they schedule excessive capacity in benign hours while leaving operations exposed outside scenario support.

Departing from exact distributional assumptions, robust and distributionally robust paradigms hedge directly against worst-case outcomes without requiring full probability knowledge. Adaptive robust optimization immunizes first-stage schedules against any realization within a budgeted uncertainty set \cite{Bertsimas2013ARO, Jiang2012Robust}, while multistage dynamic uncertainty sets model spatiotemporal correlations to mitigate over-conservatism \cite{Lorca2017DynamicRUC}. Nevertheless, worst-case protection over fixed budgets and intervals imposes heavy scheduling and operating cost penalties in calm periods. Distributionally robust optimization instead hedges against the worst-case distribution within an ambiguity set \cite{Zhu2019WassersteinDRO}, bridging stochastic and robust extremes, yet adds modeling complexity and its cost--reliability trade-off remains sensitive to fixed offline ambiguity radii under regime shifts.

Prior comparative studies have shown that the relative merits of uncertainty paradigms are fundamentally case-dependent, confirming that no single formulation uniformly dominates across all operating regimes. Pairwise comparisons indicate that the ranking between robust and stochastic formulations readily reverses across test cases \cite{Kazemzadeh2019Comparison}, while multi-year rolling evaluations reveal that stochastic benefits hinge heavily on scenario quality \cite{Schulze2016VSS}. Despite this regime dependence, conventional scheduling in industry practice and literature still relies on a single static paradigm, i.e., one uncertainty formulation fixed across all operating hours. Recent efforts have explored adapting specific components of unit commitment (UC), including deep reinforcement learning for adaptive lookahead horizons \cite{Yan2024AdaptiveHorizonUC}, quality-diversity learning for multi-alternative scheduling under a common objective \cite{Chen2026MultiAlternativeUC}, and unified or hybrid formulations combining complementary uncertainty models \cite{Zhao2013Unified, Dvorkin2015Hybrid}. However, these approaches remain confined to a fixed risk representation or a single-horizon hybrid structure rather than switching dynamically among heterogeneous paradigms online.

This raises the question of whether selecting an uncertainty modeling paradigm at each rolling decision epoch can reduce realized operating cost and improve adequacy. Addressing this question in the rolling operations breaks down into three specific research questions (RQs):
\begin{enumerate}[\renewcommand{\theenumi}{RQ\arabic{enumi}}\renewcommand{\labelenumi}{\textbf{\theenumi:}}\IEEEsetlabelwidth{\textbf{RQ3:}}]
    \item \label{rq:feasibility} How can sequential paradigm switching preserve intertemporal constraint consistency along an executable operational trajectory?
    \item \label{rq:gain} What is the value of paradigm switching, in terms of operating cost and supply adequacy, over the best static paradigm?
    \item \label{rq:predictability} Can an online policy reliably and transparently capture this value from strictly ex-ante information?
\end{enumerate}

Answering~\ref{rq:feasibility} and~\ref{rq:gain} is fundamentally complicated by intertemporal state coupling in power system scheduling. Unlike standard per-instance algorithm selection, where instances are independent and a virtual best reference simply selects the best algorithm per instance~\cite{Kerschke2019Survey}, foundational problems such as UC couple decisions across hours: at each rolling-horizon UC (RHUC) epoch, the chosen paradigm alters commitment and dispatch, shifting subsequent initial states and feasible regions via ramping limits and minimum up/down times~\cite{Tuohy2009Rolling, MoralesEspana2017Rolling, Mayne2000MPC}. Consequently, stitching together the lowest-cost hours from separate single-paradigm runs yields neither an executable schedule nor a valid switching benchmark. Preserving constraint consistency across switches~(\ref{rq:feasibility}) therefore requires embedding paradigm selection inside the physical rolling control loop so that realized operating states and commitment obligations propagate across heterogeneous formulations. On top of this, accurately quantifying the value of paradigm switching~(\ref{rq:gain}) requires an ex-post benchmark that not only follows a physically executable trajectory, but also isolates the benefit of adaptive paradigm selection from the full value of perfect foresight by retaining each paradigm's native ex-ante commitment behavior.

Capturing this value online (\ref{rq:predictability}) in practice poses further algorithmic and deployment challenges. At decision time, candidate paradigms optimize disparate risk criteria with incomparable raw objectives. Although candidate schedules can be compared on a common scenario set, solving and evaluating all candidate mixed-integer linear programming (MILP) formulations in parallel imposes a heavy computational burden. This motivates lightweight data-driven selectors to bypass exhaustive online MILP solves. Yet, constructing supervisory labels is nontrivial: delayed commitment effects misalign single-step metrics with trajectory economics, and historical logs lack counterfactuals for unchosen paradigms. Beyond offline learning, step-wise numerical selectors remain opaque black boxes that neither leverage realized-outcome feedback nor accommodate unstructured natural-language (NL) grid alerts and on-demand model adjustments. Recent advances in large language models (LLMs) for power system modeling and solver selection \cite{shen2026proopf, Li2026OptDisPro} offer a viable path to overcome these barriers through transparent reasoning, NL comprehension, and adaptive model formulation.

To address~\ref{rq:feasibility}--\ref{rq:predictability}, this paper proposes a dynamic paradigm switching framework for RHUC (Fig.~\ref{fig:framework}). The main contributions are as follows:
\begin{enumerate}
    \item To the best of the authors' knowledge, this paper is the first to propose a dynamic paradigm switching framework for state-coupled power system operations under uncertainty, demonstrated on RHUC in Fig.~\ref{fig:framework}(a)--(b). By coupling heterogeneous uncertainty formulations through a common real-time economic dispatch (ED) and operating state transition, the framework preserves intertemporal constraint consistency across switches while adapting to evolving operating regimes.
    \item An ex-post benchmark is established to isolate the value of paradigm switching from the full value of perfect foresight by evaluating ex-ante candidate schedules through counterfactual rollouts, as shown in Fig.~\ref{fig:framework}(c)--(d). Multi-season simulations on a 73-bus system demonstrate that no static formulation dominates globally, quantify the cost and adequacy improvements unlocked by paradigm switching, and show that higher switching frequencies do not necessarily improve performance.
    \item Building on the online loop and offline supervision in Fig.~\ref{fig:framework}(b)--(c), an optimization-based selector and a counterfactual-supervised machine learning policy are developed to capture this value using strictly ex-ante information, each recovering over 34\% of it with complementary strengths in cross-regime consistency and lightweight online selection.
    \item To eliminate offline training while ensuring decision transparency, a knowledge-guided agentic LLM selector with a two-tier memory architecture is introduced to integrate schedule diagnostics with episodic feedback, capturing 60.9\% of the ex-post value of paradigm switching with auditable decision rationales. Extending this selector from fixed-set paradigm switching to dynamic formulation adaptation via modular modeling skills and NL alerts further reduces load shedding in the most severe winter period by over 99\% relative to the best static baseline.
\end{enumerate}

\vspace{-0cm}

\section{Preliminaries: Unit Commitment and Static Uncertainty Paradigms}
\label{sec:preliminaries}

This section presents the stage-decomposed lookahead UC model and four representative static uncertainty paradigms.
\vspace{-0cm}

\subsection{Stage-Decomposed Lookahead UC Model}
\label{subsec:rhuc}

In rolling-horizon operations, a lookahead UC problem is solved at discrete epochs $t$ over an $H$-hour horizon $\mathcal{H}_t=\{t+1,\ldots,t+H\}$ using updated forecasts and realized prior operating states~\cite{Tuohy2009Rolling}. Let $\mathcal{G}$, $\mathcal{V}$, $\mathcal{N}$, $\mathcal{L}$, and $\mathcal{K}$ denote the sets of thermal units, renewable resources, buses, transmission lines, and upward reserve products, respectively, and let $\boldsymbol{\xi}=(P_{r,\tau}^{\mathrm{VRE}}, D_{n,\tau})_{r\in\mathcal{V},\,n\in\mathcal{N},\,\tau\in\mathcal{H}_t}$ denote a trajectory of renewable availability and nodal net demand over $\mathcal{H}_t$. Under a two-stage structure, the first-stage vector $\boldsymbol{x}=(u_{g,\tau},v_{g,\tau},w_{g,\tau})_{g\in\mathcal{G},\,\tau\in\mathcal{H}_t}$ sets binary commitment, startup, and shutdown decisions prior to uncertainty realization, whereas the second-stage vector $\boldsymbol{y}$ collects continuous recourse variables across all $\tau\in\mathcal{H}_t$, including $\tau=t+1$: thermal output $p_{g,\tau}$, upward reserve $r_{g,\tau,k}$, renewable dispatch $p_{r,\tau}^{\mathrm{VRE}}$, curtailment $p_{r,\tau}^{\mathrm{curt}}$, load shedding $p_{n,\tau}^{\mathrm{ls}}$, line flows $f_{\ell,\tau}$, and bus voltage angles $\theta_{n,\tau}$.

The cost is partitioned into a first-stage commitment cost $C_t^{\mathrm{com}}(\boldsymbol{x})$ and a second-stage recourse cost $C_t^{\mathrm{rec}}(\boldsymbol{y})$~\cite{Zheng2015Review}:
\begin{subequations}
\label{eq:rhuc_obj}
\begin{align}
C_t^{\mathrm{com}}(\boldsymbol{x})
&=\sum_{\tau\in\mathcal{H}_t}\sum_{g\in\mathcal{G}}
\big(c_g^{\mathrm{nl}}u_{g,\tau}+c_g^{\mathrm{su}}v_{g,\tau}+c_g^{\mathrm{sd}}w_{g,\tau}\big),\label{eq:rhuc_obj_com}\\
C_t^{\mathrm{rec}}(\boldsymbol{y})
&=\sum_{\tau\in\mathcal{H}_t}\bigg(
\sum_{g\in\mathcal{G}}c_g p_{g,\tau}
+\sum_{r\in\mathcal{V}}c_r^{\mathrm{curt}}p_{r,\tau}^{\mathrm{curt}} \notag\\
&\qquad\qquad
+c^{\mathrm{ls}}\sum_{n\in\mathcal{N}}p_{n,\tau}^{\mathrm{ls}}\bigg),\label{eq:rhuc_obj_rec}
\end{align}
\end{subequations}
where $c_g^{\mathrm{nl}}$, $c_g^{\mathrm{su}}$, $c_g^{\mathrm{sd}}$, $c_g$, and $c_r^{\mathrm{curt}}$ are the no-load, startup, shutdown, incremental generation, and curtailment cost coefficients, respectively, and $c^{\mathrm{ls}}$ is the unserved-demand penalty.

First-stage binary decisions $u_{g,\tau},v_{g,\tau},w_{g,\tau}\in\{0,1\}$ satisfy state-transition logic, minimum up/down time constraints, and initial lock-in requirements for all $g\in\mathcal{G}$ and $\tau\in\mathcal{H}_t$:
\begin{subequations}
\label{eq:uc_commitment}
\begin{align}
&u_{g,\tau}-u_{g,\tau-1}=v_{g,\tau}-w_{g,\tau},\quad v_{g,\tau}+w_{g,\tau}\le 1, \label{eq:uc_logic}\\
&\sum\nolimits_{j=\max\{t+1,\,\tau-\mathrm{UT}_g+1\}}^{\tau} v_{g,j}\le u_{g,\tau}, \label{eq:uc_minup}\\
&\sum\nolimits_{j=\max\{t+1,\,\tau-\mathrm{DT}_g+1\}}^{\tau} w_{g,j}\le 1-u_{g,\tau}, \label{eq:uc_mindown}\\
&u_{g,\tau}=1,\quad \text{if }u_{g,t}=1\text{ and }\tau\le t+\mathrm{UT}_g-\ell_{g,t}^{\mathrm{on}}, \label{eq:uc_lockup}\\
&u_{g,\tau}=0,\quad \text{if }u_{g,t}=0\text{ and }\tau\le t+\mathrm{DT}_g-\ell_{g,t}^{\mathrm{off}}, \label{eq:uc_lockdown}
\end{align}
\end{subequations}
where $\mathrm{UT}_g$ and $\mathrm{DT}_g$ are the minimum up and down times of unit $g$, $u_{g,t}$ is the realized commitment at hour $t$, and $\ell_{g,t}^{\mathrm{on}}$, $\ell_{g,t}^{\mathrm{off}}$ denote the consecutive online and offline hours through hour $t$, respectively, ensuring intertemporal continuity across rolling windows. Together with binary integrality,~\eqref{eq:uc_commitment} defines the first-stage feasible set $\mathcal{X}_t$.

Given $\boldsymbol{x}\in\mathcal{X}_t$, second-stage thermal generation and upward reserves are subject to capacity, reserve, and ramping constraints for all $g\in\mathcal{G}$, $k\in\mathcal{K}$, and $\tau\in\mathcal{H}_t$:
\begin{subequations}
\label{eq:uc_dispatch}
\begin{align}
&\underline{P}_g u_{g,\tau}\le p_{g,\tau},\quad p_{g,\tau}+\sum_{k\in\mathcal{K}}r_{g,\tau,k}\le\overline{P}_g u_{g,\tau}, \label{eq:uc_pmin}\\
&0\le r_{g,\tau,k}\le\overline{R}_{g,k} u_{g,\tau},\quad \sum_{g\in\mathcal{G}}r_{g,\tau,k}\ge R_{\tau,k\mid t}^{\mathrm{req}}, \label{eq:uc_rmax}\\
&p_{g,\tau}-p_{g,\tau-1}\le R_g^{\mathrm{U}}u_{g,\tau-1}+\mathrm{SU}_g v_{g,\tau}, \label{eq:uc_ramp}\\
&p_{g,\tau-1}-p_{g,\tau}\le R_g^{\mathrm{D}}u_{g,\tau}+\mathrm{SD}_g w_{g,\tau}, \label{eq:uc_ramp_down}
\end{align}
\end{subequations}
where $\underline{P}_g$ and $\overline{P}_g$ are output limits, $\overline{R}_{g,k}$ is the reserve capability of unit $g$ for product $k$, $R_g^{\mathrm{U}},R_g^{\mathrm{D}}$ and $\mathrm{SU}_g,\mathrm{SD}_g$ are online and startup/shutdown ramp limits, $R_{\tau,k\mid t}^{\mathrm{req}}$ is the shared day-ahead reserve requirement, and $p_{g,t}$ is the realized output at hour $t$.

Under realization $\boldsymbol{\xi}$, renewable utilization, nodal power balance, and DC transmission limits hold for all $r\in\mathcal{V}$, $n\in\mathcal{N}$, $\ell\in\mathcal{L}$, and $\tau\in\mathcal{H}_t$:
\begin{subequations}
\label{eq:uc_network}
\begin{align}
&p_{r,\tau}^{\mathrm{VRE}}+p_{r,\tau}^{\mathrm{curt}}=P_{r,\tau}^{\mathrm{VRE}},\quad p_{r,\tau}^{\mathrm{VRE}},\,p_{r,\tau}^{\mathrm{curt}}\ge 0, \label{eq:uc_vre}\\
&\sum_{g\in\mathcal{G}_n}p_{g,\tau}+\sum_{r\in\mathcal{V}_n}p_{r,\tau}^{\mathrm{VRE}}+p_{n,\tau}^{\mathrm{ls}}-D_{n,\tau}\notag\\
&\qquad=\sum_{\ell\in\mathcal{L}_n^+}f_{\ell,\tau}-\sum_{\ell\in\mathcal{L}_n^-}f_{\ell,\tau}, \label{eq:uc_balance}\\
&f_{\ell,\tau}=B_\ell\big(\theta_{i(\ell),\tau}-\theta_{j(\ell),\tau}\big),\quad -\overline{F}_\ell\le f_{\ell,\tau}\le\overline{F}_\ell, \label{eq:uc_dcflow}\\
&0\le p_{n,\tau}^{\mathrm{ls}}\le\max\{D_{n,\tau},0\},\quad \theta_{\mathrm{ref},\tau}=0, \label{eq:uc_slack}
\end{align}
\end{subequations}
where $\mathcal{G}_n$ and $\mathcal{V}_n$ denote thermal and renewable units at bus $n$, $\mathcal{L}_n^+$ and $\mathcal{L}_n^-$ denote outgoing and incoming lines at bus $n$, line $\ell=(i(\ell),j(\ell))$ has susceptance $B_\ell$ and thermal limit $\overline{F}_\ell$, and $\mathrm{ref}$ indexes the reference bus.

\subsection{Two-Stage Recourse and Static Uncertainty Paradigms}
\label{subsec:rhuc_paradigms}

Given $\boldsymbol{x}\in\mathcal{X}_t$ and realization $\boldsymbol{\xi}$, the minimum lookahead recourse cost is
\begin{equation}
\label{eq:dispatch_recourse}
\begin{aligned}
Q_t(\boldsymbol{x},\boldsymbol{\xi})=\min_{\boldsymbol{y}}\quad & C_t^{\mathrm{rec}}(\boldsymbol{y}) \\
\text{s.t.}\quad & \eqref{eq:uc_dispatch}\text{--}\eqref{eq:uc_network}.
\end{aligned}
\end{equation}
Uncertainty paradigms differ in how they aggregate the recourse cost $Q_t(\boldsymbol{x},\boldsymbol{\xi})$ over $\mathcal{H}_t$. Specifically, four representative paradigms, namely deterministic UC (DUC), stochastic UC (SUC), CVaR-penalized SUC (CVaR-SUC), and adaptive robust UC (RUC), define the recourse cost function $\Psi_t^m(\boldsymbol{x})$ as
\begin{subequations}
\label{eq:paradigm_criteria}
\begin{align}
\Psi_t^{\mathrm{DUC}}(\boldsymbol{x})
&=Q_t(\boldsymbol{x},\widehat{\boldsymbol{\xi}}_t),\label{eq:det_rhuc}\\
\Psi_t^{\mathrm{SUC}}(\boldsymbol{x})
&=\sum_{\omega\in\Omega_t}p_\omega
Q_t(\boldsymbol{x},\boldsymbol{\xi}_t^\omega),\label{eq:suc_rhuc}\\
\Psi_t^{\mathrm{CVaR\text{-}SUC}}(\boldsymbol{x})
&=\Psi_t^{\mathrm{SUC}}(\boldsymbol{x})
+\lambda\operatorname{CVaR}_{\beta}
\big[Q_t(\boldsymbol{x},\boldsymbol{\xi})\big],\label{eq:cvar_rhuc}\\
\Psi_t^{\mathrm{RUC}}(\boldsymbol{x})
&=\max_{\boldsymbol{\xi}\in\mathcal{U}_t}
Q_t(\boldsymbol{x},\boldsymbol{\xi}).\label{eq:ruc_rhuc}
\end{align}
\end{subequations}
Here, $\widehat{\boldsymbol{\xi}}_t$ is the nominal point forecast issued at epoch $t$, $\{\boldsymbol{\xi}_t^\omega\}_{\omega\in\Omega_t}$ is a discrete scenario set with probabilities $p_\omega$, and $\operatorname{CVaR}_{\beta}$ is the upper-tail expectation of recourse cost under $(\Omega_t,p_\omega)$ at confidence level $\beta\in(0,1)$ with risk weight $\lambda\ge0$~\cite{Rockafellar2000CVaR}. RUC instead hedges against the worst-case recourse cost over a budgeted uncertainty set $\mathcal{U}_t$~\cite{Bertsimas2013ARO}. While DUC, SUC, and CVaR-SUC maintain power balance via load shedding alone, RUC additionally allows penalized nodal overgeneration spill in~\eqref{eq:uc_balance} to guarantee relatively complete recourse over $\mathcal{U}_t$.

Given $\Psi_t^m(\boldsymbol{x})$ for any paradigm $m$, the two-stage lookahead UC problem solved at epoch $t$ is
\begin{equation}
\label{eq:paradigm_instantiation}
\min_{\boldsymbol{x}\in\mathcal{X}_t}
\big\{C_t^{\mathrm{com}}(\boldsymbol{x})+\Psi_t^m(\boldsymbol{x})\big\}.
\end{equation}

In conventional rolling-horizon operations, a single paradigm is fixed offline and re-solved across epochs, implementing near-term commitments while a real-time ED determines continuous dispatch once uncertainty is realized. These four fixed-paradigm implementations serve as the static baselines in this study.

\section{Dynamic Paradigm Switching Framework}
\label{sec:framework}

Building on the preliminary models in Section~\ref{sec:preliminaries}, this section develops the proposed dynamic paradigm switching framework to address~\ref{rq:feasibility}--\ref{rq:predictability}. We first formalize state-inheriting rolling-horizon execution and closed-loop sequential paradigm selection (\ref{rq:feasibility}), then establish ex-post benchmarks to quantify the attainable value of paradigm switching (\ref{rq:gain}), and finally develop quantitative and knowledge-guided agentic ex-ante selection policies (\ref{rq:predictability}).

\subsection{Rolling-Horizon Execution and State Inheritance}
\label{subsec:rhuc_execution}

Across a total operating period of $T$ hours, RHUC operates on two nested timescales. In the inner scheduling loop, the lookahead UC problem~\eqref{eq:paradigm_instantiation} is solved every $\rho$ hours over a moving $H$-hour horizon, implementing only the first $\rho$ hours as binding commitments and discarding the remaining lookahead decisions. In the outer switching loop, the uncertainty paradigm is updated every $L$ hours at decision epochs $t\in\mathcal{T}=\{0,L,2L,\ldots,T-L\}$ and held fixed across the $L$-hour window $\mathcal{B}_t=\{t+1,\ldots,t+L\}$, where $1\le\rho\le L\le H\le T$. The operating state inherited at epoch $t$ is defined as
\begin{equation}
\label{eq:selection_state}
\boldsymbol{s}_t=
\big(u_{g,t},\,p_{g,t},\,
\ell_{g,t}^{\mathrm{on}},\,\ell_{g,t}^{\mathrm{off}}\big)_{g\in\mathcal{G}}.
\end{equation}
Complementing $\boldsymbol{s}_t$, the ex-ante information set $\mathcal{I}_t$ collects all operational information available at epoch $t$, including the point forecast $\widehat{\boldsymbol{\xi}}_t$, uncertainty characterizations $(\Omega_t,\{p_\omega\})$ and $\mathcal{U}_t$, reserve requirements $R_{\tau,k\mid t}^{\mathrm{req}}$, realized grid history, and any auxiliary operational context such as external advisories.

For notational simplicity, the remainder of this section focuses on the nominal case $\rho=L$, where UC is solved once per epoch $t$ and its decisions over $\mathcal{B}_t$ directly form the binding commitment action $\boldsymbol{a}_t$. Given $\boldsymbol{a}_t$, a real-time ED determines continuous dispatch as the actual uncertainty $\boldsymbol{\xi}^{\mathrm{RT}}_{\mathcal{B}_t}$ unfolds, advancing the operating state to the next epoch via
\begin{equation}
\label{eq:rhuc_transition}
\boldsymbol{s}_{t+L} = F_L\big(\boldsymbol{s}_t, \boldsymbol{a}_t, \boldsymbol{\xi}^{\mathrm{RT}}_{\mathcal{B}_t}\big).
\end{equation}

This state-inheriting formulation directly resolves~\ref{rq:feasibility} despite the structural heterogeneity of candidate uncertainty paradigms. Although the paradigms differ in their second-stage uncertainty representations and lookahead recourse variables, executing every binding action through the common real-time ED transition~\eqref{eq:rhuc_transition} decouples paradigm-specific modeling from physical evolution and passes a unified realized state to the next epoch. Initializing any subsequent paradigm from $\boldsymbol{s}_t$ strictly enforces remaining minimum up/down-time lock-ins~\eqref{eq:uc_lockup}--\eqref{eq:uc_lockdown} and anchors ramping limits~\eqref{eq:uc_ramp}--\eqref{eq:uc_ramp_down} to the realized output $p_{g,t}$, preserving intertemporal constraint consistency along the closed-loop trajectory across arbitrary paradigm switches.

\subsection{Closed-Loop Sequential Paradigm Selection}
\label{subsec:closed_loop_selection}

Sequential paradigm selection is formalized as a closed-loop optimal control problem over the candidate paradigm set $\mathcal{P}=\{\mathrm{DUC},\mathrm{SUC},\mathrm{CVaR\text{-}SUC},\mathrm{RUC}\}$. These four representative formulations span the spectrum from nominal point-forecast scheduling to worst-case hedging, while the proposed state-inheriting framework is formulation-agnostic and directly accommodates other two-stage models sharing $\mathcal{X}_t(\boldsymbol{s}_t)$. At epoch $t$, conditioning~\eqref{eq:paradigm_instantiation} on $(\boldsymbol{s}_t,\mathcal{I}_t)$ gives the lookahead UC problem for each candidate $m\in\mathcal{P}$:
\begin{equation}
\label{eq:paradigm_uc}
\min_{\boldsymbol{x}\in\mathcal{X}_t(\boldsymbol{s}_t)}
\big\{C_t^{\mathrm{com}}(\boldsymbol{x})
+\Psi_t^m(\boldsymbol{x};\boldsymbol{s}_t,\mathcal{I}_t)\big\},
\end{equation}
yielding a lookahead schedule $\boldsymbol{x}_t^m$ whose decisions over $\mathcal{B}_t$ form the binding action $\boldsymbol{a}_t^m$.

Given a binding action $\boldsymbol{a}$ and realization $\boldsymbol{\xi}$ over $\mathcal{B}_t$, the real-time ED in~\eqref{eq:rhuc_transition} sequentially solves the sub-hourly (e.g., 5-minute) dispatch counterpart of~\eqref{eq:dispatch_recourse} across $\mathcal{B}_t$ with commitments fixed by $\boldsymbol{a}$. The realized stage cost over $\mathcal{B}_t$ is
\begin{equation}
\label{eq:stage_cost_def}
J_t(\boldsymbol{a},\boldsymbol{\xi}) = C_t^{\mathrm{op}}(\boldsymbol{a},\boldsymbol{\xi}) + c^{\mathrm{ls}}\,\mathrm{ENS}_t(\boldsymbol{a},\boldsymbol{\xi}),
\end{equation}
where $C_t^{\mathrm{op}}(\boldsymbol{a},\boldsymbol{\xi})$ aggregates commitment, generation, and curtailment costs over $\mathcal{B}_t$, and $\mathrm{ENS}_t(\boldsymbol{a},\boldsymbol{\xi})$ is the cumulative energy not served (ENS) across the sub-hourly ED intervals. Unlike the two-stage lookahead partition $(C_t^{\mathrm{com}}, C_t^{\mathrm{rec}})$ in~\eqref{eq:rhuc_obj}, $J_t$ evaluates realized outcomes over $\mathcal{B}_t$ along the economic--adequacy split.

\begin{figure}[!t]
\centering
\includegraphics[width=0.8\columnwidth]{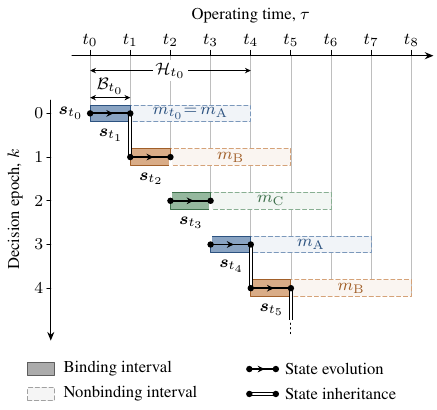}
\vspace{-0.2cm}
\caption{RHUC with dynamic paradigm switching and state inheritance, illustrated for $H=4L$ and $t_k=t_0+kL$. At decision epoch $t_k$, the paradigm $m_{t_k}=\pi(\boldsymbol{s}_{t_k},\mathcal{I}_{t_k})$ optimizes over $\mathcal{H}_{t_k}$, and only its binding interval $\mathcal{B}_{t_k}$ is executed. Horizontal arrows show the resulting state evolution, and vertical double lines pass the terminal state to the next epoch.}
\label{fig:rhuc_selection}
\vspace{-0.35cm}
\end{figure}

An online selection policy $\pi:(\boldsymbol{s}_t,\mathcal{I}_t)\mapsto m_t\in\mathcal{P}$ dynamically chooses the uncertainty paradigm for window $\mathcal{B}_t$, as illustrated in Fig.~\ref{fig:rhuc_selection}. The sequential paradigm selection problem is formulated as
\begin{subequations}
\label{eq:selection_problem}
\begin{align}
\min_{\pi}\quad
&\mathbb{E}\!\left[
\sum_{t\in\mathcal{T}}
J_t\big(\boldsymbol{a}_t,\boldsymbol{\xi}^{\mathrm{RT}}_{\mathcal{B}_t}\big)
\right]\label{eq:selection_objective}\\
\text{s.t.}\quad
&m_t=\pi(\boldsymbol{s}_t,\mathcal{I}_t)\in\mathcal{P}, && \forall t\in\mathcal{T},\label{eq:paradigm_choice}\\
&\boldsymbol{a}_t=\boldsymbol{a}_t^{m_t}, && \forall t\in\mathcal{T},\label{eq:selection_action}\\
&\boldsymbol{s}_{t+L}=F_L\big(\boldsymbol{s}_t,\boldsymbol{a}_t,\boldsymbol{\xi}^{\mathrm{RT}}_{\mathcal{B}_t}\big), && \forall t\in\mathcal{T},\label{eq:selection_transition}
\end{align}
\end{subequations}
where $\boldsymbol{s}_0$ is the given initial operating state, and the expectation in~\eqref{eq:selection_objective} is taken over the realized uncertainty trajectory $\boldsymbol{\xi}^{\mathrm{RT}}$ and the closed-loop state path induced by $\pi$.

Formulation~\eqref{eq:selection_problem} casts dynamic paradigm switching as a closed-loop model predictive control problem~\cite{Mayne2000MPC} that includes static scheduling as the special case $\pi(\cdot)\equiv m$. Solving~\eqref{eq:selection_problem} exactly via backward dynamic programming is intractable, because future realizations are unknown online and combinatorial paradigm branching across $\mathcal{T}$ requires a prohibitive number of MILP solves. Accordingly, we next establish ex-post benchmarks and tractable ex-ante policies.

\subsection{Ex-Post Benchmarks}
\label{subsec:benchmarks_and_oracle}

We first establish two ex-post benchmarks to quantify the value of perfect foresight and isolate the portion achievable through paradigm switching.

\subsubsection{PF-RHUC Benchmark}
Perfect-foresight RHUC (PF-RHUC) replaces the lookahead forecast in~\eqref{eq:det_rhuc} with the realized trajectory $\boldsymbol{\xi}^{\mathrm{RT}}_{\mathcal{H}_t}$ at each epoch $t$, executes the resulting binding action $\boldsymbol{a}_t$, and advances the state via~\eqref{eq:rhuc_transition} (Fig.~\ref{fig:reference_benchmarks}(b)). Because future realizations are fed directly into the deterministic UC, PF-RHUC establishes a cost lower bound reflecting the value of perfect foresight rather than the value of paradigm switching.

\subsubsection{PF-greedy Benchmark}
\begin{figure}[!t]
\centering
\includegraphics[width=0.88\columnwidth]{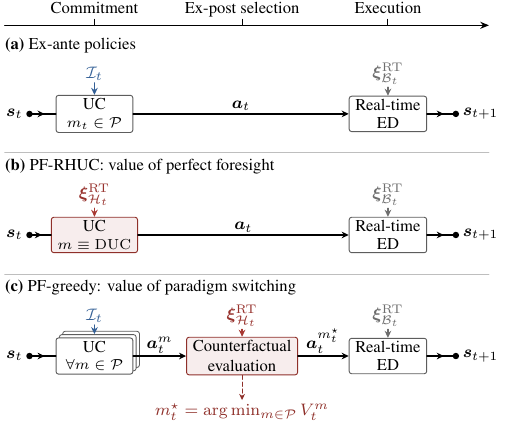}
\vspace{-0.35cm}
\caption{Information flow of ex-ante policies and ex-post benchmarks. Blue, red, and gray arrows denote ex-ante information, ex-post information, and physical realizations, respectively.}
\label{fig:reference_benchmarks}
\vspace{-0.5cm}
\end{figure}

Unlike PF-RHUC, the perfect-foresight greedy (PF-greedy) benchmark restricts ex-post information to paradigm selection while keeping all UC solves strictly ex-ante (Fig.~\ref{fig:reference_benchmarks}(c)). To capture multi-period commitment effects without combinatorial branching across~\eqref{eq:selection_problem}, PF-greedy evaluates each candidate $m\in\mathcal{P}$ by rolling out the static policy $\pi(\cdot)\equiv m$ over the decision epochs $\mathcal{T}_t = \{t, t+L, \ldots, t+H-L\}$ covering $\mathcal{H}_t$. Starting from the common inherited state $\boldsymbol{s}_t^m = \boldsymbol{s}_t$, each counterfactual branch recursively solves~\eqref{eq:paradigm_uc} on $(\boldsymbol{s}_\tau^m, \mathcal{I}_\tau)$ to obtain the binding action $\boldsymbol{a}_\tau^m$ and advances its branch state via~\eqref{eq:rhuc_transition}, $\boldsymbol{s}_{\tau+L}^m = F_L(\boldsymbol{s}_\tau^m, \boldsymbol{a}_\tau^m, \boldsymbol{\xi}^{\mathrm{RT}}_{\mathcal{B}_\tau})$, for all $\tau\in\mathcal{T}_t$. Accumulating the realized stage costs~\eqref{eq:stage_cost_def} yields the counterfactual rollout cost
\begin{equation}
\label{eq:pfgreedy_cost}
V_t^m = \sum_{\tau\in\mathcal{T}_t} J_\tau\big(\boldsymbol{a}_\tau^m,\boldsymbol{\xi}^{\mathrm{RT}}_{\mathcal{B}_\tau}\big).
\end{equation}
PF-greedy then selects
\begin{equation}
\label{eq:oracle_winner}
m_t^\star = \arg\min_{m\in\mathcal{P}} V_t^m,
\end{equation}
deploys only its first-window binding action $\boldsymbol{a}_t^{m_t^\star}$ to advance the realized state $\boldsymbol{s}_{t+L} = F_L(\boldsymbol{s}_t, \boldsymbol{a}_t^{m_t^\star}, \boldsymbol{\xi}^{\mathrm{RT}}_{\mathcal{B}_t})$, and discards the remaining counterfactual steps before repeating at $t+L$.
 Because every schedule $\boldsymbol{a}_\tau^m$ is generated purely from ex-ante information $\mathcal{I}_\tau$, PF-greedy preserves each paradigm's native commitment behavior and isolates the attainable value of paradigm switching from the full value of perfect foresight.

\subsection{Quantitative Ex-Ante Selection Policies}
\label{subsec:ex_ante_policies}

Unlike the ex-post benchmarks above, practical operations rely strictly on ex-ante information at both the selection and commitment stages, as shown in Fig.~\ref{fig:reference_benchmarks}(a). Over the fixed candidate set $\mathcal{P}$, two quantitative ex-ante selectors are developed: an optimization-based policy that evaluates candidate schedules over a common adaptive scenario library, and a data-driven policy trained on offline counterfactual rollouts to predict cost and adequacy differentials.

\subsubsection{EA-greedy Selector}
\label{subsubsec:ea_greedy}
Ex-ante greedy (EA-greedy) is the online counterpart to PF-greedy. Because the objectives under~\eqref{eq:paradigm_criteria} reflect disparate risk criteria and cannot be compared directly, EA-greedy evaluates every lookahead schedule $\boldsymbol{x}_t^m$ on a common historical forecast-error scenario library via a single-solve recourse problem, replacing both the realized trajectory $\boldsymbol{\xi}^{\mathrm{RT}}$ and the multi-step counterfactual rollout in~\eqref{eq:pfgreedy_cost}.

At epoch $t$, EA-greedy forms a conditional scenario pool $\mathcal{E}_t$ by superimposing historical $H$-hour forecast-error trajectories from the same season and hour of day onto the point forecast $\widehat{\boldsymbol{\xi}}_t$. Because solving the $H$-hour recourse problem~\eqref{eq:dispatch_recourse} across the full pool $\mathcal{E}_t$ is prohibitive online, EA-greedy weights these trajectories by similarity to $\mathcal{I}_t$ (day-ahead levels, ramps, and recent residuals) and compresses $\mathcal{E}_t$ into a small set of representative scenarios $\{(\boldsymbol{\xi}_t^{(k)}, w_{t,k})\}$ for lookahead cost scoring. Solving~\eqref{eq:paradigm_uc} on $(\boldsymbol{s}_t,\mathcal{I}_t)$ for each $m\in\mathcal{P}$ yields $(\boldsymbol{x}_t^m,\boldsymbol{a}_t^m)$, with lookahead cost score
\begin{equation}
\label{eq:candidate_eval_cost}
S_t^m = C_t^{\mathrm{com}}(\boldsymbol{x}_t^m) + \sum_{k} w_{t,k}\, Q_t(\boldsymbol{x}_t^m, \boldsymbol{\xi}_t^{(k)}).
\end{equation}

Conversely, evaluating only the binding window $\mathcal{B}_t$ is lightweight and can retain the full pool $\mathcal{E}_t$ to guard against tail dilution from scenario compression. Evaluating each $\boldsymbol{a}_t^m$ across $\mathcal{E}_t$ via~\eqref{eq:stage_cost_def} gives its worst-case binding-window risk $R_t^m = \max_{\boldsymbol{\xi}\in\mathcal{E}_t}\mathrm{ENS}_t(\boldsymbol{a}_t^m,\boldsymbol{\xi}_{\mathcal{B}_t})$. Given a risk-differential tolerance $\delta\ge 0$, EA-greedy then selects
\begin{equation}
\label{eq:ea_greedy_selection}
\begin{aligned}
\widetilde{\mathcal{P}}_t &= \big\{m\in\mathcal{P} : R_t^m \le \min_{m'\in\mathcal{P}} R_t^{m'} + \delta\big\}, \\
m_t &= \arg\min_{m\in\widetilde{\mathcal{P}}_t} S_t^m.
\end{aligned}
\end{equation}

\subsubsection{EA-ML Predictive Policy}
\label{subsubsec:cml_policy}
To avoid solving all candidate UCs and ED subproblems online, the ex-ante machine learning (EA-ML) policy maps operational states directly to each candidate's anticipated rollout cost and adequacy impacts, aligning with the trajectory-level objective~\eqref{eq:selection_objective} to select the minimum-cost paradigm.

\begin{table}[!t]
\caption{Ex-Ante Features of the EA-ML Policy}
\label{tab:cml_features}
\centering
\footnotesize
\setlength{\tabcolsep}{4pt}
\begin{tabular}{@{}>{\raggedright\arraybackslash}p{68pt}
    >{\raggedright\arraybackslash}p{\dimexpr0.95\columnwidth-68pt-2\tabcolsep\relax}@{}}
\toprule
\textbf{Category} & \textbf{Key Operational Content} \\
\midrule
Net-load forecast & Regional 24-h mean, peak, valley, and maximum hourly ramps \\
\addlinespace[1.5pt]
VRE penetration & Current and 24-h projected renewable capacity shares \\
\addlinespace[1.5pt]
Forecast error history & Regional bias, RMSE, and signed max errors for load, wind, PV, and net load \\
\addlinespace[1.5pt]
System operating state & Online capacity, generation, up/down flexibility, and committed unit lock-ins \\
\addlinespace[1.5pt]
Economic state & Online fuel cost, available startup cost, and online no-load cost \\
\addlinespace[1.5pt]
Scenario uncertainty & Quantile interval widths of 6- and 24-h regional peak net load \\
\addlinespace[1.5pt]
Calendar & Harmonic encodings of hour, weekday, and day of year \\
\addlinespace[1.5pt]
Recent adequacy & Realized ENS and historical coverage duration \\
\addlinespace[1.5pt]
DUC vulnerability proxies & Flexibility margins, tightness, line loading, and solver status of nominal DUC schedule \\
\bottomrule
\end{tabular}
\vspace{-0.35cm}
\end{table}

As summarized in Table~\ref{tab:cml_features}, EA-ML constructs an ex-ante feature vector $\boldsymbol{\phi}_t$ from $(\boldsymbol{s}_t,\mathcal{I}_t)$, fixed system parameters, and DUC vulnerability proxies. These proxies come from a single online DUC solve on $(\boldsymbol{s}_t,\mathcal{I}_t)$ to gauge nominal schedule fragility.

Supervisory labels are generated offline via counterfactual rollouts over historical trajectories. From each historical state $\boldsymbol{s}_t$, EA-ML branches over $\mathcal{H}_t$ into a baseline rolled out solely under DUC and, for each $m\in\mathcal{P}\setminus\{\mathrm{DUC}\}$, an intervention branch deploying $m$ for the first $K$ decision epochs before reverting to DUC. Reverting to a common DUC tail isolates the downstream impact of a near-term switch to $m$. For each branch $m$, its cumulative operating cost and ENS over $\mathcal{H}_t$ are
\begin{equation}
\label{eq:branch_outcomes}
\begin{aligned}
C_t^m &= \sum_{\tau\in\mathcal{T}_t} C_\tau^{\mathrm{op}}\big(\boldsymbol{a}_\tau^m,\boldsymbol{\xi}^{\mathrm{RT}}_{\mathcal{B}_\tau}\big), \\
E_t^m &= \sum_{\tau\in\mathcal{T}_t} \mathrm{ENS}_\tau\big(\boldsymbol{a}_\tau^m,\boldsymbol{\xi}^{\mathrm{RT}}_{\mathcal{B}_\tau}\big).
\end{aligned}
\end{equation}
EA-ML then learns the differentials relative to DUC:
\begin{equation}
\label{eq:differential_labels}
y_{t,m}^{C} = C_t^{m} - C_t^{\mathrm{DUC}}, \qquad
y_{t,m}^{E} = E_t^{m} - E_t^{\mathrm{DUC}}.
\end{equation}
Predicting relative differentials filters out seasonal base-load variance, while separating $y_{t,m}^C$ and $y_{t,m}^E$ decouples routine cost variations from sparse ENS events.

Six histogram-based gradient boosting regression heads are trained on $\boldsymbol{\phi}_t$ to predict $\{(y_{t,m}^C,\, y_{t,m}^E)\}_{m \in \mathcal{P}\setminus\{\mathrm{DUC}\}}$. Online, at each epoch $t$, EA-ML selects the paradigm minimizing the predicted rollout cost differential:
\begin{equation}
\label{eq:cml_online_selection}
m_t = \arg\min_{m\in\mathcal{P}} \big\{\widehat{y}_{t,m}^C + c^{\mathrm{ls}}\,\widehat{y}_{t,m}^E\big\},
\end{equation}
with $\widehat{y}_{t,\mathrm{DUC}}^C=\widehat{y}_{t,\mathrm{DUC}}^E=0$. If DUC is selected, the schedule computed for feature extraction is deployed directly; otherwise, only the chosen paradigm is solved on $(\boldsymbol{s}_t,\mathcal{I}_t)$ via~\eqref{eq:paradigm_uc}, capping online computation at two UC solves per epoch.

\subsection{Knowledge-Guided Adaptive Agentic Policy}
\label{subsec:agent_methodology}

Although EA-ML avoids multi-model online solves, it still faces three structural limitations: it requires thousands of offline counterfactual rollouts for training, operates as a black-box regressor without auditable rationales, and cannot accommodate new formulations beyond $\mathcal{P}$ without retraining. To overcome these limitations, a knowledge-guided agentic LLM selector is developed in two configurations:
\begin{enumerate}
    \item \textbf{Agent-std} operates strictly within the fixed $\mathcal{P}$, combining operational observations, lightweight diagnostics on a nominal DUC probe, and episodic memory with realized-outcome feedback.
    \item \textbf{Agent-flex} extends Agent-std beyond $\mathcal{P}$ via modular modeling skills and unstructured NL alerts to address operational vulnerabilities and extreme events.
\end{enumerate}

\subsubsection{Agent-std}
\label{subsec:agent_harness}

Fig.~\ref{fig:agent_harness} illustrates the agent harness embedded in the rolling-horizon loop. Embedding an LLM in power system scheduling requires bounded reasoning latency over long rolling horizons, strictly ex-ante inputs, and strict enforcement of operational constraints. To satisfy these requirements, the harness combines a two-tier memory architecture with diagnostic tools and a validation gate:

\textbf{Working Memory:} A single-epoch workspace dedicated to decision epoch $t$. It receives the operational briefing $\mathcal{O}_t$, records diagnostic checks on the nominal schedule, and is reset once \texttt{commit} is accepted so that reasoning context does not grow over time.

\textbf{Episodic Memory:} An operational log maintained across epochs that records selected paradigms, physical rationales, and revisit conditions specifying when the current paradigm should be reassessed. After real-time dispatch completes for window $\mathcal{B}_t$, the realized $C_t^{\mathrm{op}}$, $\mathrm{ENS}_t$, and forecast errors are appended to the record, enabling a brief review of whether the expected risks occurred to guide subsequent decisions.

At epoch $t$, the harness first solves a nominal DUC on $(\boldsymbol{s}_t,\mathcal{I}_t)$ via~\eqref{eq:paradigm_uc} as a diagnostic probe. The briefing $\mathcal{O}_t$ summarizes $(\boldsymbol{s}_t,\mathcal{I}_t)$ and the DUC probe into system upward headroom, locked thermal capacity, lookahead net-load ramps, recent forecast-error bias, reserve tightness, and recent realized ENS. The agent then aligns physical grid vulnerabilities with model uncertainty coverage through four core tools:
\begin{figure}[!t]
\centering
\includegraphics[width=0.85\columnwidth]{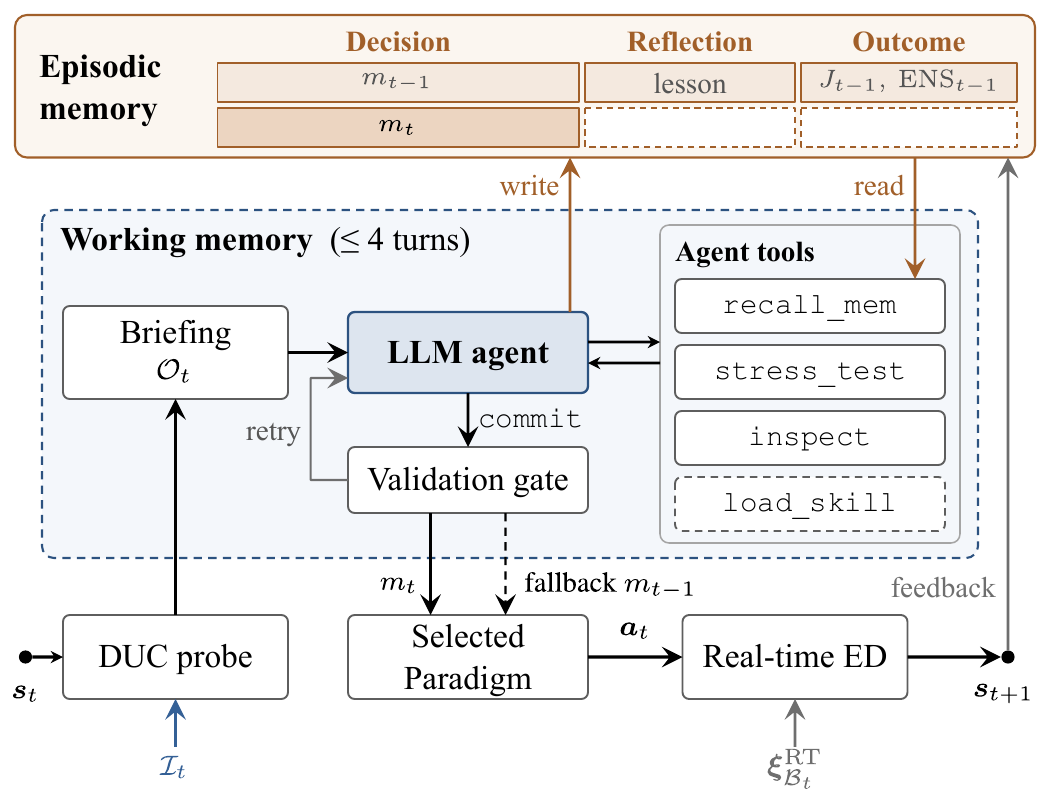}
\vspace{-0.2cm}
\caption{LLM agent harness with a two-tier memory architecture.}
\label{fig:agent_harness}
\vspace{-0.3cm}
\end{figure}

\begin{itemize}
    \item \texttt{recall\_mem}: Retrieves past decisions, active revisit conditions, realized outcomes, and reviews from episodic memory across recent epochs or similar operating regimes.
    \item \texttt{stress\_test}: Evaluates the DUC probe algebraically over a $1\text{--}6$\,h lookahead against persistent forecast bias, historical 95th-percentile errors, or steep net-load ramps, quantifying headroom and ramping deficits without additional UC solves.
    \item \texttt{inspect}: Examines regional ramping margins, inter-area line loadings, and unit lock-ins, and checks the stochastic scenario set $\Omega_t$ and robust uncertainty set $\mathcal{U}_t$ to compare model coverage against identified risks.
    \item \texttt{commit}: Submits the chosen paradigm $m_t$ along with its physical triggers, rationale, and revisit condition.
\end{itemize}
The validation gate checks all tool calls and model configurations within a fixed turn limit, prompting retries on invalid outputs and falling back to $m_{t-1}$ if no valid decision is accepted. The accepted paradigm $m_t$ is then solved via~\eqref{eq:paradigm_uc} and executed via~\eqref{eq:rhuc_transition}, reusing the DUC probe when $m_t=\mathrm{DUC}$ to keep the same two-solve cap as EA-ML.

\subsubsection{Agent-flex}
\label{subsec:agent_flexibility_method}

Because the agent selects models by reasoning over formulation descriptions rather than trained regression heads, Agent-flex can incorporate new UC formulations beyond $\mathcal{P}$ as modular modeling skills without retraining. To keep routine decisions lightweight, it maintains only a concise skill index and invokes \texttt{load\_skill} on demand to load a skill's formulation, trigger conditions, and configurable parameters when diagnostics indicate a need. Specifically, three modeling skills are provided:
\begin{itemize}
    \item \texttt{re-matched\_suc}: Replaces the offline-calibrated scenario set $\Omega_t$ in~\eqref{eq:suc_rhuc} with online condition-matched scenarios synthesized from historical residuals to mitigate under-coverage during atypical weather or error drifts.
    \item \texttt{zonal\_part}: Safeguards reserve deliverability under transmission congestion by augmenting the system-wide reserve requirements~\eqref{eq:uc_rmax} with regional floors across reserve products $k\in\mathcal{K}$, alongside first-5-minute supply protection based on output, ramping, and startup limits.
    \item \texttt{horizon\_adap\_ruc}: Configures the robust protection window $W \le H$ and cumulative uncertainty budget $\Gamma$ of $\mathcal{U}_t$ in~\eqref{eq:ruc_rhuc}, allowing the agent to calibrate short-term or extended ramp protection on demand.
\end{itemize}

Beyond preset modular skills, Agent-flex exploits unstructured NL operational alerts in $\mathcal{I}_t$, such as temporary extreme-weather advisories, that cannot be encoded in fixed feature vectors. When an alert indicates localized renewable shortfalls or corridor risks over an upcoming window, Agent-flex directly augments the lookahead UC formulation with targeted stress scenarios or adequacy constraints. All constraints~\eqref{eq:uc_commitment}--\eqref{eq:uc_network} remain intact, enabling proactive unit commitment and ramping ahead of the risk window while preserving intertemporal and operational constraint consistency.

\section{Case Studies}
\label{sec:case_studies}

\subsection{System and Data Setup}
\label{subsec:system_data_setup}

The proposed framework is evaluated on the three-area, 73-bus RTS-GMLC system with 120 transmission lines \cite{Barrows2020RTSGMLC}. In addition to the thermal and curtailable utility-scale wind/solar photovoltaic (PV) resources in Section~\ref{subsec:rhuc}, hydro units are dispatched continuously and rooftop PV is netted from demand. Rolling operations adopt $H=24$\,h, default $L=\rho=1$\,h, and 5-minute real-time ED intervals.

To evaluate out-of-sample performance across seasonal regimes while preserving temporal continuity, two nonconsecutive 7-day blocks per season (56 days total) are selected from the whole dataset as the test set $\mathcal{D}_{\mathrm{test}}$. Symmetric 3-day buffers before and after each block are excluded from both model fitting and evaluation to prevent temporal leakage from rolling lookaheads and lagged features. The remaining 259 days form the development set $\mathcal{D}_{\mathrm{dev}}$, yielding 5,985 valid training samples after omitting segment-end hours with incomplete 24-h lookaheads. To eliminate pre-test state bias, all policies initialize each test block from an identical state $\boldsymbol{s}_0$ produced by a 72-h PF-RHUC warm-up over the preceding buffer and then evolve independently.

\subsection{Paradigm and Policy Parameter Setup}
\label{subsec:paradigm_parameter_setup}

Thermal operating costs and the shared day-ahead reserve requirements $R_{\tau,k\mid t}^{\mathrm{req}}$ in~\eqref{eq:uc_rmax} across upward regulation (5-min), spinning (10-min), and flexibility (20-min) products follow the standard RTS-GMLC specifications. The value of lost load is set to $c^{\mathrm{ls}}=\$10{,}000$/MWh, the overgeneration spill penalty to $\$20{,}000$/MWh, and the renewable curtailment cost to $c_r^{\mathrm{curt}}=\$1$/MWh, while hydro and reserve provision costs are set to zero.

\textbf{SUC and CVaR-SUC:} Scenario sets $\Omega_t$ for~\eqref{eq:suc_rhuc}--\eqref{eq:cvar_rhuc} are built from 12-dimensional hourly residuals $e_{a,c,h} = \overline{\xi}^{\mathrm{RT}}_{a,c,h} - \widehat{\xi}^{\mathrm{DA}}_{a,c,h}$ in $\mathcal{D}_{\mathrm{dev}}$ across the three areas and four uncertain quantities (gross load, wind, utility-scale PV, and rooftop PV). Contiguous 24-h residual trajectories are stratified by season and 6-h diurnal block into 16 conditional pools, each reduced offline to four probability-weighted scenarios (two extreme cumulative net-load error trajectories and two $k$-medoids centroids) superimposed onto day-ahead forecasts, with $\beta=0.9$ and $\lambda=0.1$ in~\eqref{eq:cvar_rhuc}.

\textbf{RUC:} Upward and downward deviation bounds in~\eqref{eq:ruc_rhuc} are determined separately for each area $a$ and asset class $c$ from historical 95\% and 5\% quantiles, respectively:
\begin{equation}
\label{eq:ruc_bounds}
\begin{aligned}
d_{a,c}^+ &= \max\{q_{0.95}(e_{a,c}), 0\}, \\
d_{a,c}^- &= \max\{-q_{0.05}(e_{a,c}), 0\}.
\end{aligned}
\end{equation}
Reflecting that intra-day uncertainty predominantly threatens short-term dispatch flexibility, perturbations are confined to the first three lookahead hours ($W=3$\,h), with subsequent hours fixed to nominal forecasts. The uncertainty set permits at most two area--asset pairs to deviate concurrently in each hour, subject to a cumulative budget cap of $\Gamma = 6$. The resulting RUC is solved via column-and-constraint generation.

\textbf{EA-greedy:} Conditional trajectory matching incorporates observed forecast residuals over the preceding 6\,h. Each conditional pool $\mathcal{E}_t$ is reduced to eight evaluation scenarios $\{\boldsymbol{\xi}_t^{(k)}\}$ comprising two extreme net-load error trajectories and six weighted $k$-medoids centroids, while the risk-differential tolerance $\delta$ is calibrated at the 25th percentile of positive risk differentials on $\mathcal{D}_{\mathrm{dev}}$.

\textbf{EA-ML:} Offline counterfactual rollouts over $\mathcal{D}_{\mathrm{dev}}$ adopt an intervention horizon of $K=3$ epochs (3\,h), matching the critical multi-hour ramping window to capture sustained commitment effects. To prevent overfitting to the 267-dimensional feature vector $\boldsymbol{\phi}_t$, the six regression heads are trained on the target differentials~\eqref{eq:differential_labels} with $200$ boosting iterations, a learning rate of $0.05$, a maximum depth of $3$, a minimum of $64$ samples per leaf, and an $L_2$ regularization weight of $5$.

\textbf{Agent and Solver Configuration:} DeepSeek V4.1 Flash is accessed via API as the LLM reasoning backbone. All UC problems are solved using Gurobi~13.0.2 on a 56-core AMD EPYC~7663 server with 8 threads per solve, a 600\,s time limit, and a 1.0\% optimality gap.
\vspace{-0cm}

\subsection{Overall Closed-Loop Performance}
\label{subsec:overall_performance}

\begin{table}[!t]
\caption{Closed-Loop Performance Comparison over $\mathcal D_{\mathrm{test}}$}
\vspace{-0.15cm}
\label{tab:overall_results}
\centering
\footnotesize
\setlength{\tabcolsep}{2.5pt}
\begin{tabular*}{0.98\columnwidth}{@{\extracolsep{\fill}}llrrrr@{}}
\toprule
Category & Policy & \makecell{$C^{\mathrm{op}}$\\(M\$)} & \makecell{ENS\\(MWh)} & \makecell{Total cost\\(M\$)} & \makecell{$\Delta$ vs.\\PF-RHUC} \\
\midrule
Oracle & \textit{PF-RHUC} & 71.98 & 666 & 78.65 & --- \\
\midrule
Nominal & DUC~\cite{Carrion2006MILP} & 73.99 & 8{,}412 & 158.11 & $+101.0\%$ \\
\midrule
\multirow{3}{*}{Static} & SUC~\cite{Papavasiliou2013MultiArea} & 76.04 & 3{,}786 & 113.90 & $+44.8\%$ \\
 & CVaR-SUC~\cite{Huang2014CVaRUC} & 76.11 & 3{,}363 & 109.75 & $+39.5\%$ \\
 & RUC~\cite{Bertsimas2013ARO} & 78.30 & 1{,}287 & 91.16 & $+15.9\%$ \\
\midrule
\multirow{4}{*}{Switching} & EA-greedy & 77.82 & 1{,}167 & 89.49 & $+13.8\%$ \\
 & EA-ML & \textbf{77.46} & 1{,}198 & 89.45 & $+13.7\%$ \\
 & Agent-std & 77.67 & \textbf{1{,}051} & \textbf{88.18} & {\boldmath$+12.1\%$} \\
\cmidrule(lr){2-6}
 & \textit{PF-greedy} & 75.26 & 1{,}101 & 86.27 & $+9.7\%$ \\
\bottomrule
\end{tabular*}

\vspace{3pt}
\parbox{0.98\columnwidth}{\raggedright\scriptsize Italicized entries denote ex-post benchmarks.}
\vspace{-0.35cm}
\end{table}

\begin{figure}[!t]
\centering
\includegraphics[width=0.9\columnwidth]{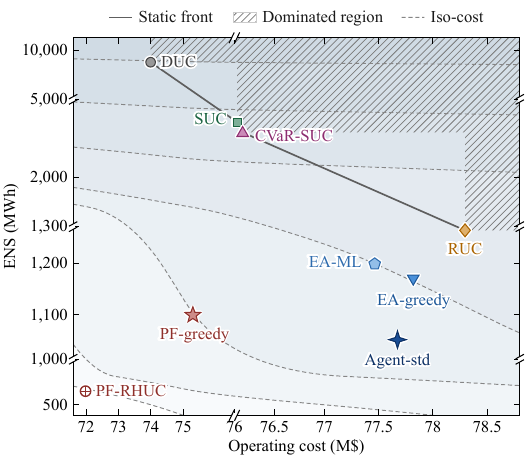}
\vspace{-0.22cm}
\caption{Operating cost versus ENS of all policies over $\mathcal D_{\mathrm{test}}$. The solid line connects the four static paradigms and the dashed lines are iso-cost contours of total cost, with lighter shading indicating lower total costs. Both axes are piecewise scaled.}
\label{fig:pareto_cost_ens}
\vspace{-0.4cm}
\end{figure}

\begin{figure}[!t]
\centering
\includegraphics[width=0.95\columnwidth]{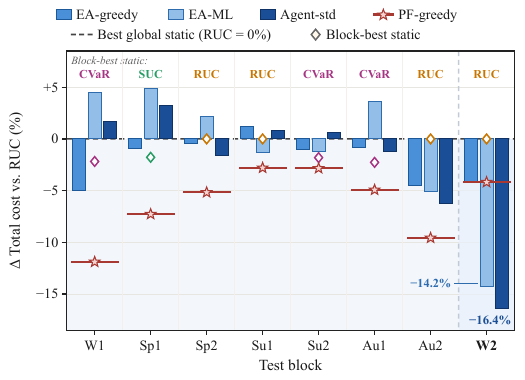}
\vspace{-0.22cm}
\caption{Block-wise total-cost change vs.\ RUC (0\%) across the eight 7-day blocks (W1--W2: Winter; Sp1--Sp2: Spring; Su1--Su2: Summer; Au1--Au2: Autumn, in chronological order). Top labels and hollow diamonds mark each block's best static model; stars mark PF-greedy.}
\label{fig:test_block_perf}
\vspace{-0.52cm}
\end{figure}

Table~\ref{tab:overall_results} and Fig.~\ref{fig:pareto_cost_ens} report the aggregate operating cost and ENS over $\mathcal{D}_{\mathrm{test}}$, while Fig.~\ref{fig:test_block_perf} compares block-wise total-cost changes across the eight test blocks, where total cost $C^{\mathrm{op}}+c^{\mathrm{ls}}\mathrm{ENS}$ evaluates~\eqref{eq:selection_objective}.

\textbf{Static Baselines:} As shown in Fig.~\ref{fig:pareto_cost_ens}, the four static formulations trace a monotonic cost--adequacy trade-off from DUC to RUC. Although RUC achieves the lowest aggregate total cost at $+15.9\%$ above PF-RHUC and serves as the best static baseline, no static paradigm dominates globally: RUC leads in four blocks, CVaR-SUC in three, and SUC in one (Fig.~\ref{fig:test_block_perf}). With 62--88\% of total ENS concentrated in W2 across all policies except PF-RHUC, leaner static models suffer severe winter adequacy shortfalls, whereas fixing RUC globally incurs persistent over-commitment costs across milder blocks.

\textbf{Ex-Post Benchmarks:} PF-RHUC sets a \$78.65\,M perfect-foresight lower bound. In contrast, PF-greedy narrows the gap to PF-RHUC from $+15.9\%$ to $+9.7\%$ at \$86.27\,M, outperforming the block-best static model in all eight blocks in Fig.~\ref{fig:test_block_perf} and establishing a \$4.89\,M (5.4\%) value of paradigm switching relative to RUC, thereby addressing~\ref{rq:gain}.

\textbf{Quantitative Ex-Ante Selectors:} Both EA-greedy and EA-ML simultaneously reduce $C^{\mathrm{op}}$ and ENS relative to RUC, breaking outside the static-dominated region (Fig.~\ref{fig:pareto_cost_ens}). They narrow the gap to PF-RHUC to $+13.8\%$ and $+13.7\%$, capturing 34.1\% and 35.1\% of the ex-post value of paradigm switching to answer~\ref{rq:predictability} affirmatively. Fig.~\ref{fig:test_block_perf} further contrasts their block-wise mechanisms: EA-greedy delivers steady cross-regime savings, outperforming RUC in seven of eight blocks by up to 5.0\% in W1. Conversely, EA-ML uses leaner models across the seven milder blocks to save \$0.76\,M in $C^{\mathrm{op}}$ while keeping total-cost increases within $+4.9\%$, and concentrates protection in W2 to cut ENS by 245\,MWh and total cost by 14.2\%, surpassing hourly PF-greedy as analyzed in Section~\ref{subsec:sensitivity_interval}.

\textbf{Agent-std:} As shown in Table~\ref{tab:overall_results} and Fig.~\ref{fig:pareto_cost_ens}, Agent-std further improves over both quantitative selectors. Relative to RUC, it trims $C^{\mathrm{op}}$ by 0.8\% and ENS by 18.3\%, narrowing the gap to PF-RHUC to $+12.1\%$ at \$88.18\,M and attaining the lowest ex-ante cumulative ENS at 1{,}051\,MWh, even edging out PF-greedy. It captures 60.9\% of the ex-post value of paradigm switching, roughly $1.75\times$ that of EA-ML and EA-greedy. In Fig.~\ref{fig:test_block_perf}, Agent-std beats EA-ML in six of eight blocks, achieves the lowest ex-ante total cost in Sp2, Au2, and W2, and cuts W2 total cost by 16.4\% below RUC versus 4.2\% for hourly PF-greedy while keeping milder-block increases within $+3.2\%$. Its decision mechanism is analyzed in Section~\ref{subsec:agent_effectiveness}.

\textbf{Computational Efficiency:} The three online selectors exhibit distinct runtime bottlenecks. Even when parallelized across candidates, EA-greedy is governed at every epoch by the slowest candidate solve, typically RUC, plus ED evaluation, averaging 5.8\,min with a 12.0\,min peak. Meanwhile, EA-ML and Agent-std avoid solving all candidates concurrently and instead incur a lightweight sequential selection stage followed by solving only the chosen paradigm, requiring no second UC solve when DUC is selected. Empirically, this selection overhead consists of the 10.6\,s DUC probe plus 1.5\,s for EA-ML inference, or 22.7\,s on average and 1.7\,min at peak for Agent-std reasoning. Across all three policies, total online decision and solution times are acceptable for hourly operations, and can be reduced further on higher-performance hardware.

\subsection{Sensitivity to Paradigm Switching Interval}
\label{subsec:sensitivity_interval}

\begin{figure}[!t]
\centering
\includegraphics[width=0.84\columnwidth]{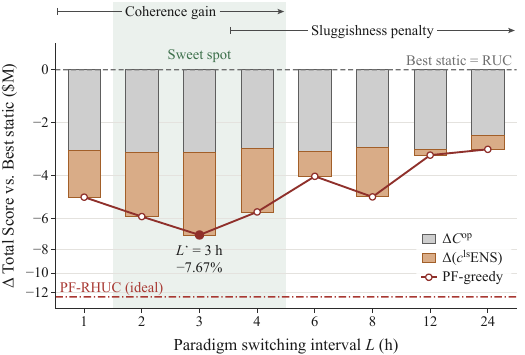}
\vspace{-0.22cm}
\caption{Sensitivity of PF-greedy performance to the paradigm switching interval $L$ relative to the best static baseline (RUC).}
\label{fig:sensitivity_L}
\vspace{-0.52cm}
\end{figure}

While the default configuration switches paradigms hourly ($L=1\,\text{h}$), this is neither necessarily optimal in state-coupled operations nor always preferred by operators seeking stable schedules. To isolate the intrinsic effect of the switching interval $L$ without online estimation errors or $L$-specific retraining, PF-greedy is evaluated across $L \in \{1, 2, 3, 4, 6, 8, 12, 24\}\,\text{h}$ with $\rho=1\,\text{h}$, updating $m_t^\star$ every $L$ hours while re-solving $m_t^\star$ hourly within $\mathcal{B}_t$. Fig.~\ref{fig:sensitivity_L} plots the net total-cost differential of PF-greedy against RUC across $\mathcal{D}_{\mathrm{test}}$ and decomposes it into $C^{\mathrm{op}}$ and ENS. Rather than degrading monotonically with $L$, the total cost follows a quasi-U-shaped profile governed by two competing mechanisms:

\textbf{Coherence Gain} ($1\text{--}4\,\text{h}$): Because PF-greedy relies on finite 24-h rollouts, switching hourly on transient forecast updates can induce boundary friction between consecutive commitment schedules. Multi-hour persistence aligns with thermal minimum up/down times and ramping trajectories: extending the interval from $1\,\text{h}$ to $3\,\text{h}$ yields an additional \$2.09\,M saving, reducing $\mathrm{ENS}$ from $1{,}101$ to $902\,\text{MWh}$ and $C^{\mathrm{op}}$ by \$0.11\,M.

\textbf{Sluggishness Penalty} ($4\text{--}24\,\text{h}$): Conversely, extending the interval toward $24\,\text{h}$ erodes the value of paradigm switching as a locked paradigm is forced to span heterogeneous diurnal regimes. Because a locked paradigm cannot invoke conservative models ahead of localized ramps without over-committing across calm hours, $\mathrm{ENS}$ rebounds to $1{,}233\text{--}1{,}264\,\text{MWh}$ at $12\text{--}24\,\text{h}$ alongside higher $C^{\mathrm{op}}$ at $24\,\text{h}$, though day-ahead selection at $L=24\,\text{h}$ still beats RUC via daily and seasonal adaptation.

\textbf{Sweet Spot} ($2\text{--}4\,\text{h}$): Balancing these two effects yields an optimal window that peaks at $3\,\text{h}$, achieving a 7.67\% total-cost reduction below RUC with only eight paradigm evaluations per day. Physically, this timescale matches the typical duration of intra-day operating regimes, such as morning load pick-ups, midday solar peaks, and evening ramps, suggesting that switching benefits come from tracking structural regime shifts rather than hourly fluctuations.

Thus, in state-coupled rolling operations, faster switching is not necessarily superior: aligning paradigm reassessment with multi-hour intra-day regime transitions simultaneously stabilizes control-room scheduling rules, reduces online computational overhead, and improves closed-loop performance.

\vspace{-0.2cm}

\subsection{Agentic Mechanism, Auditability, and Flexibility}
\label{subsec:agent_evaluation}

Building on the overall performance in Section~\ref{subsec:overall_performance}, this subsection examines the decision mechanism and auditability of Agent-std within $\mathcal{P}$, and evaluates the flexibility of Agent-flex under operational vulnerabilities and extreme events.

\subsubsection{Decision Mechanism and Auditability}
\label{subsec:agent_effectiveness}

Agent-std outperforms the memoryless, step-wise EA-greedy and EA-ML selectors, and even surpasses hourly PF-greedy in W2, through revisit-conditioned persistence and episodic outcome feedback. Averaging only 2.1 switches daily, it avoids both the boundary friction of hourly switching and the sluggishness penalty of blind multi-hour locking identified in Section~\ref{subsec:sensitivity_interval}. Instead, the agent employs non-uniform, event-triggered persistence: holding DUC during benign regimes until explicit triggers warrant a switch to conservative paradigms. This selective rigor is confirmed by the audit log: 91.2\% of transitions into CVaR-SUC or RUC are directly preceded by \texttt{stress\_test} or \texttt{inspect} calls verifying physical risks such as ramping deficits, unit lock-ins, or reserve shortfalls.

\begin{table}[!t]
\caption{Performance Comparison on the Most Severe Winter Block (W2)}
\vspace{-0.15cm}
\label{tab:agent_flex}
\centering
\footnotesize
\setlength{\tabcolsep}{2.2pt}
\begin{tabular*}{0.92\columnwidth}{@{\extracolsep{\fill}}lrrrr@{}}
\toprule
Policy & \makecell{$C^{\mathrm{op}}$\\(M\$)} & \makecell{ENS\\(MWh)} & \makecell{Total cost\\(M\$)} & \makecell{$\Delta$ vs.\\Agent-std} \\
\midrule
RUC               & 7.81 & 991.65 & 17.72 & $+19.7\%$ \\
Agent-std                       & 7.54 & 726.77 & 14.81 & ---       \\
Agent-flex w/o warning          & \textbf{7.49} & 201.66 & 9.51 & $-35.8\%$ \\
Agent-flex w/ warning           & 7.65 & \textbf{6.23} & \textbf{7.71} & $\bm{-48.0\%}$ \\
\bottomrule
\end{tabular*}
\vspace{-0cm}
\end{table}

\begin{figure}[!t]
\centering
\fcolorbox{black}{gray!10}{\begin{minipage}{0.95\columnwidth}\footnotesize\raggedright
\textbf{Epoch:} December 17, 2020, 16:00.\\
\textbf{Briefing $\mathcal{O}_t$:} Persistent positive
net-load error averages 0.94\,GW over the past 3\,h,
while online thermal headroom is only 0.20\,GW.
CVaR-SUC has been held for 11\,h.\\
\textbf{Recent outcome:} The previous hour's error
reached 1.6\,GW, concentrated in Area~3;
ENS was 12\,MWh.\\[2pt]
\textbf{Diagnostic evidence and reflection:}\\
1. \texttt{inspect}: Area~3 has no nominal
DUC thermal headroom at $h+1$ and $h+2$;
an Area~1 unit remains locked on.\\
2. \texttt{stress\_test}: Continuing the observed
bias produces hypothetical supply gaps of approximately
0.4--0.5\,GW at $h+1$ and $h+2$, with corridor overloads.
A historical-tail check corroborates the risk.
Both checks fail at $h+3$ due to insufficient ramping of committed units.\\
3. Episodic-memory reflection:
The observed ENS triggers reconsideration of the
previous paradigm choice.\\[2pt]
\textbf{Decision:} \texttt{commit}:
CVaR-SUC $\rightarrow$ RUC.\\
\textbf{Rationale:}
Persistent positive bias exceeds CVaR-SUC coverage
amid depleted regional flexibility, motivating RUC's worst-case protection. Reassess when local headroom recovers or significant
ENS recurs.
\end{minipage}}
\vspace{-0.05cm}
\caption{An illustrative Agent-std decision log linking
recent outcomes, diagnostic evidence, and paradigm
selection.}
\label{fig:agent_rationale}
\vspace{-0.55cm}
\end{figure}

Fig.~\ref{fig:agent_rationale} illustrates the agent's feedback-triggered reasoning during a winter-block supply shortfall. Upon encountering realized ENS, episodic memory triggers a review, prompting a targeted diagnostic sequence. The agent then uses \texttt{inspect} to identify grid vulnerabilities and \texttt{stress\_test} to quantify ramping risks under sustained forecast bias. This verifiable evidence chain informs the paradigm switch and establishes an explicit revisit condition. Linking each switch to explicit physical checks makes paradigm selection transparent and auditable, supporting operator trust and control-room adoption.

\subsubsection{Skill Adaptation and Alert Intervention}
\label{subsec:agent_flexibility}

Table~\ref{tab:agent_flex} evaluates Agent-flex on the severest winter test block. Without external warnings, Agent-flex reduces operating cost by 0.7\% and ENS by 72.3\% compared with Agent-std, lowering the total cost by 35.8\%. This gain stems from online operational vulnerability diagnostics, with modular skills active for 147 of 168 hours: 107, 24, and 16 hours for \texttt{re-matched\_suc}, \texttt{zonal\_part}, and \texttt{horizon\_adap\_ruc}, respectively.

\begin{figure}[!t]
\centering
\includegraphics[width=0.85\columnwidth]{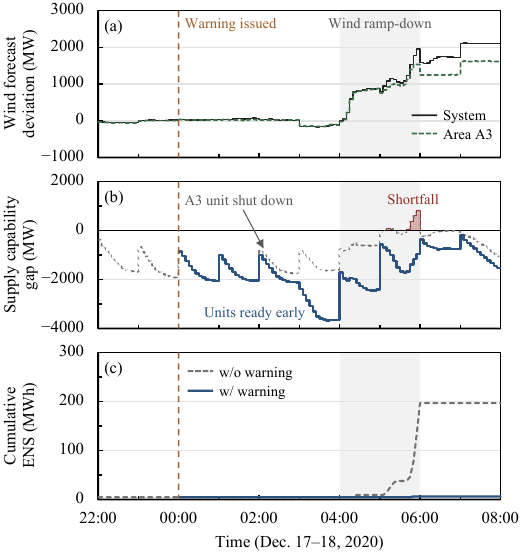}
\vspace{-0.32cm}
\caption{Warning intervention during the wind shortfall. (a) Wind forecast deviations: positive values indicate overforecasting. (b) Supply capability gap: thermal demand minus reachable output capacity. (c) Cumulative ENS of each trajectory. The dashed line marks the intervention, and the shaded area indicates the warning risk window.}
\label{fig:warning_intervention}
\vspace{-0.4cm}
\end{figure}

Beyond internal skill adaptation, Agent-flex assimilates unstructured external alerts to mitigate emerging extreme events, evaluated on a severe wind-shortfall event on December 18. In the unassisted Agent-flex trajectory, an acute wind drop during 05:00--06:00 causes 187.54\,MWh of ENS, accounting for 93\% of its weekly total. To test alert intervention, the agent is provided at 00:00, four hours prior to the risk window, with a synthetic NL meteorological advisory: \textit{``From 04:00 to 06:00 today, available wind output in Area~3 may rapidly fall to near zero, with the risk of low output continuing until noon; Area~1 may also experience a significant decline in wind output.''} In response, Agent-flex adapts the lookahead UC formulation by adding a targeted stress scenario and adequacy constraints ahead of the risk window.

Fig.~\ref{fig:warning_intervention} illustrates the resulting physical mechanism and operational impact. As shown in Fig.~\ref{fig:warning_intervention}(a) and (b), although both trajectories face identical wind forecast deviations, their commitment and ramping paths diverge sharply: the unassisted run shuts down an Area~3 unit early and incurs a positive supply capability gap during the wind ramp-down, whereas the warning-assisted run pre-commits slow-ramping units to preserve upward headroom. Consequently, as reported in Fig.~\ref{fig:warning_intervention}(c) and Table~\ref{tab:agent_flex}, event ENS drops from 187.54 to 1.59\,MWh at a modest \$0.16\,M increase in operating cost, cutting W2 total cost by 48.0\% relative to Agent-std to \$7.71\,M.

\vspace{-0cm}
\section{Conclusion}
\label{sec:conclusion}

This paper moves beyond static uncertainty modeling in power system operations by proposing a dynamic paradigm switching framework for RHUC. Specifically, sequential paradigm selection is formulated as a state-coupled closed-loop control problem, where propagating realized operating states through a common real-time ED preserves intertemporal constraint consistency across heterogeneous formulations. To isolate the value of paradigm switching from that of perfect foresight, PF-greedy evaluates candidate schedules through ex-post counterfactual rollouts. Three strictly ex-ante policies are developed to capture this value online: the optimization-based EA-greedy, the counterfactual-supervised EA-ML, and the knowledge-guided LLM policy Agent-std, which combines physical diagnostics with episodic memory for training-free, auditable switching. Agent-flex extends this policy beyond fixed candidate sets to dynamic formulation adaptation via modular modeling skills and NL alerts. Multi-season case studies on the three-area, 73-bus RTS-GMLC system demonstrate that no static formulation uniformly dominates across regimes and that paradigm switching improves both operating cost and supply adequacy, revealing an optimal intermediate interval balancing commitment coherence and regime adaptability. In particular, PF-greedy reduces total cost by up to 7.67\% below the best static baseline RUC, while EA-greedy and EA-ML recover over 34\% of the hourly switching value and Agent-std reaches 60.9\%. Agent-flex further cuts severest-winter ENS by over 99\% relative to RUC, demonstrating the effectiveness of dynamic formulation adaptation under grid emergencies.

\vspace{-0cm}
% Allow slight inter-item compression to preserve the 10-page layout.
\renewcommand{\IEEEbibitemsep}{0pt minus 0.4pt}
\bibliographystyle{IEEEtran}
\bibliography{IEEEabrv,ref}

\end{document}